\documentclass[aps,superscriptaddress,twocolumn,twoside,floatfix,prl,a4paper]{revtex4-2}

\usepackage{times}
\usepackage{epsfig}
\usepackage{amsfonts}
\usepackage{amsmath}
\usepackage{amssymb,amsthm}
\usepackage{xcolor,colortbl}
\usepackage{multirow}
\usepackage{braket}
\usepackage{latexsym}
\usepackage{tabularx}
\usepackage{amsfonts}
\usepackage{mathrsfs}
\usepackage{natbib}
\usepackage{verbatim}
\usepackage{gensymb}
\usepackage{caption}
\usepackage{subcaption}
\usepackage{ragged2e}
\usepackage{ulem}
\DeclareCaptionJustification{justified}{\justifying}
\usepackage{blkarray}
\usepackage{graphicx}
\usepackage[export]{adjustbox}
\newcommand{\ba}{\begin{eqnarray}}
\newcommand{\ea}{\end{eqnarray}}

\usepackage[colorlinks=true,linkcolor=blue,citecolor=magenta,urlcolor=blue]{hyperref}
\allowdisplaybreaks

\begin{document}

\title{Device independent quantum key activation with nonlocality dilution}

\author{Subhendu B. Ghosh}
\affiliation{Department of Physics of Complex Systems, S. N. Bose National Centre for Basic Sciences, Block JD, Sector III, Salt Lake, Kolkata 700 106, India}
\author{Ranendu Adhikary}
\affiliation{Department of Physics and Center for Quantum Frontiers of Research and Technology (QFort), National Cheng Kung University, Tainan 701, Taiwan}
\author{Ram Krishna Patra}
\affiliation{HUN-REN Institute for Nuclear Research, PO Box 51, H-4001 Debrecen, Hungary}

\begin{abstract}
Nonlocal correlations are the fundamental resource for device-independent quantum key distribution (DIQKD). Stronger nonlocality, in terms of larger violations of facet Bell inequalities, is generally associated with better nonlocal resources. However, the precise relationship between nonlocality and key generation is still not well understood. In this work, we demonstrate that DIQKD key activation can occur even with a strict decrease in the degree of nonlocality. Specifically, we construct a two-parameter family of quantum correlations for which the Brown–Fawzi–Fawzi (BFF) lower bound on the key rate vanishes. We show that a suitable wiring of two copies of these correlations yields a strictly positive BFF key rate over an open region of the parameter space. This activation occurs despite a strict reduction in the Bell inequality violation. We refer to this decrease of the Bell value of the correlation as nonlocality dilution. The mechanism behind this activation is the unequal reduction in Eve's and Bob's uncertainties about Alice's outcome under wiring. This demonstrates that an increase in the degree of nonlocality is not a necessary condition for key activation. Finally, we discuss a possible resource-theoretic interpretation of this key activation phenomenon.
\end{abstract}

\maketitle

\section{Introduction}
Quantum nonlocality is the phenomenon in which correlations between measurement outcomes on entangled particles cannot be explained by any local hidden variable model. It is one of the most fundamental differences between quantum mechanics and classical physics \cite{Bell1964}. Apart from its foundational importance, quantum nonlocality has become a powerful resource for quantum information processing \cite{Brunner2014,Buhrman2010}. In particular, it forms the basis of device-independent (DI) protocols. In these protocols, security is certified from the observed measurement statistics without making assumptions about the internal workings of the devices. Important applications of quantum nonlocality include device-independent quantum key distribution (DIQKD) \cite{Ekert1991,Barrett2005a,Acin2006,Acin2007,Adhikary2026key}, device-independent randomness certification and amplification \cite{Pironio2010,Colbeck2012}, and self-testing of quantum states and measurements \cite{supic2020,adhikary2024self,adhikary2024self1,Balanzo-Juando2026}.

However, the relationship between the degree of Bell inequality violation and the security of DIQKD is still not well understood. Although Bell nonlocality is a necessary resource for DIQKD, not all nonlocal correlations are useful for key generation. Some nonlocal correlations fail to certify a positive key rate in standard DIQKD protocols \cite{Farkas2021}. On the other hand, certain nonlocal correlations allow key generation even with arbitrarily small Bell inequality violations \cite{Farkas2024,Wooltorton2024}. Therefore, identifying which nonlocal correlations are cryptographically useful remains an important challenge.

Similar to entanglement, nonlocality can also be distilled through free operations. Nonlocality distillation is the process of obtaining stronger nonlocal correlations from multiple copies of weaker nonlocal correlations through wiring. It has emerged as an important research direction. It has implications for certifying post-quantum correlations, improving the usefulness of quantum nonlocality, and developing resource theories of nonlocality \cite{Forster2009,Brunner2009,Eftaxias2023,Naik2023}. Here, stronger nonlocality refers to a higher violation of a facet Bell inequality in the corresponding nonlocality scenario. For example, in the \((2,2,2)\) scenario, the CHSH value is commonly used to quantify the degree of nonlocality. Motivated by nonlocality distillation, Ulu et al.~\cite{Ulu2025PRL} recently demonstrated that DIQKD key generation can be activated by wiring multiple copies of a nonlocal correlation. Specifically, they considered a nonlocal correlation with a vanishing BFF lower bound on the key rate. By wiring two copies of this correlation, they obtained a correlation with a strictly positive BFF lower bound on the key rate. This key activation was also accompanied by an increase in the CHSH value. The key rates of both the initial and the final correlations were computed using the Brown-Fawzi-Fawzi (BFF) method \cite{Brown2024}, which provides a computable lower bound on the DI key rate. This raises the following question: Is an increase in the CHSH value necessary for key activation? In particular, can wiring multiple copies of a nonlocal correlation certify a positive key rate while reducing the CHSH value?

We note that earlier results on correlations with finite nonlocality but zero key rate \cite{Farkas2021}, and on perfect key generation from correlations with arbitrarily small nonlocality \cite{Farkas2024,Wooltorton2024}, do not directly answer this question. The correlations that allow key generation with arbitrarily small nonlocality are self-testable extremal points of the quantum set. In a sense, they can be regarded as pure quantum correlations. In contrast, the correlations with finite nonlocality and zero key rate are highly mixed interior points of the quantum set. This distinction has also been discussed in \cite{Wooltorton2024}. However, when only two or a few copies of a nonlocal box are manipulated through wiring, the initial and final correlations may remain `relatively close' to each other in the correlation space. Therefore, the relationship between nonlocality distillation and key activation in the regime of few-copy wiring requires careful investigation.

In this work, we answer this question in the negative. We demonstrate that key activation through wiring is possible even when the CHSH value strictly decreases. This establishes that key activation does not necessarily require nonlocality distillation. Specifically, we construct a two-parameter family of nonlocal correlations for which the BFF lower bound on the key rate vanishes. We show that wiring two copies of these correlations yields a strictly positive BFF lower bound on the key rate over an open region of the parameter space. We verify this result numerically for randomly chosen correlations within this region. However, the resulting correlation has a strictly lower CHSH value than the original correlation. This demonstrates that key activation can occur without CHSH nonlocality distillation. Our findings reveal a richer structure of the nonlocal resources relevant to DIQKD.

This raises a further question: Can key activation, despite a decrease in the CHSH value, be witnessed by an increase in the tilted-CHSH value? Previous studies have shown that the magnitude of the CHSH violation alone does not determine the usefulness of nonlocal correlations for quantum information processing. Other Bell expressions can reveal operational properties of nonlocal correlations that are not captured by the CHSH value \cite{Bamps2015,Acin2012,Wooltorton2024,Farkas2024,Brukner2004,Alimuddin2023, Ghosh2024}. To address this question, we show that the wired correlation has a strictly lower CHSH value than the original correlation. However, it has a strictly higher tilted-CHSH value for a suitable tilt parameter $\beta$. We then discuss the possibility of using linear Bell inequalities to identify the cryptographic usefulness of nonlocal correlations.
\section{Device Independent key activation}
\label{sec:prelim}

A bipartite no-signalling box is characterized by a conditional probability distribution $P(a,b|x,y)$, where $x \in \mathcal{X}$ and $y \in \mathcal{Y}$ are the inputs and $a \in \mathcal{A}$ and $b \in \mathcal{B}$ are the outputs of Alice and Bob respectively, with no a priori restriction on the cardinalities of these sets. The no-signalling conditions $\sum_b P(a,b|x,y) = \sum_b P(a,b|x,y')$ for all $a, x, y, y'$ and $\sum_a P(a,b|x,y) = \sum_a P(a,b|x',y)$ for all $b, y, x, x'$ ensure that no information is communicated between the parties through the box. A correlation box $P(a,b|x,y)$ is called a quantum correlation if it can be realized by local measurements on a shared entangled state, i.e.:
\begin{equation}
P(a,b|x,y) = \text{tr}\left[\rho_{AB} (M^a_x \otimes N^b_y)\right],
\label{eq:quantum_corr}
\end{equation}
where $\rho_{AB}$ is a bipartite quantum state shared between Alice and Bob, and $\{M^a_x\}$ and $\{N^b_y\}$ are local positive operator-valued measures (POVMs) of Alice and Bob respectively. Quantum correlations are nonlocal if and only if they violate a Bell inequality. In this work, we focus on the simplest nontrivial scenario with binary inputs \textit{i.e.}  $\mathcal{X}=\mathcal{Y}=\mathcal{A}=\mathcal{B}=\{0,1\}$. Thus $|\mathcal{X}| = |\mathcal{Y}| = |\mathcal{A}| = |\mathcal{B}| = 2$, corresponding to the $(2,2,2)$ Bell scenario. In this setting, nonlocality is in general quantified via the CHSH expression
\begin{equation}
S = \langle A_0 B_0 \rangle + \langle A_0 B_1 \rangle + \langle A_1 B_0 \rangle - \langle A_1 B_1 \rangle,
\label{eq:CHSH}
\end{equation}
where $\langle A_x B_y \rangle = \sum_{a,b} (-1)^{a+b} P(a,b|x,y)$. Local boxes satisfy $S \leq 2$, quantum boxes satisfy the Tsirelson bound $S \leq 2\sqrt{2}$~\cite{Cirelson1980}, and no-signalling boxes satisfy $S \leq 4$~\cite{Popescu1994}.

When Alice and Bob have access to multiple nonlocal correlations, they may process them using free operations that preserve locality. One such class consists of local operations and shared randomness (LOSR). A broader class allows wirings among several boxes, together with classical communication before the external inputs are received. These operations are known as wirings and classical
communication prior to the inputs (WCCPI)~\cite{Gallego2012}. In the bipartite case, WCCPI and LOSR are equivalent when the convertibility of nonlocal correlations is considered \cite{Gallego2017}. Wiring combines multiple independent copies of a box to produce a new box. Alice and Bob share $n$ independent copies of a box $P(a,b|x,y)$. At each step, Alice and Bob input into one of the boxes, and depending on their inputs and outputs so far, determine their inputs to the next box. The final outputs of Alice and Bob are determined by their respective inputs and outputs accumulated across all boxes. The resulting wired box $W(P^n)$ is thus a new no-signalling box whose statistics are determined entirely by the wiring functions and the original box $P$. Henceforth, we use $P$ as a shorthand for $P(a,b|x,y)$ for brevity. In this work, we consider wiring of two copies of a box, i.e., $W(P^2)$.

An important operational application of nonlocal correlations is device-independent quantum key distribution (DIQKD). In a DIQKD protocol, Alice and Bob aim to establish a secret key by performing local measurements on a shared entangled state, without requiring a characterization of the internal workings of their devices. Security is certified from the
observed statistics $P(a,b|x,y)$, under the standard
assumptions of DIQKD, including independent input
choices, isolation of the laboratories, and authenticated
public classical communication. We consider a DIQKD protocol in the $(2,2,2)$ scenario,
with two parties, each having two inputs and two outputs.
Alice and Bob use the same measurement settings for
Bell testing and key generation, with $(x^\star,y^\star)$
chosen as the designated key-generation input pair.
Although many standard DIQKD protocols introduce a
third measurement setting on Bob's side to improve
the key rate, we restrict ourselves to the settings
already involved in the CHSH test. This restriction
allows us to study the cryptographic usefulness of
the given $(2,2,2)$ correlation without introducing
additional measurements.

We analyze security in the asymptotic regime against
collective attacks, using one-way classical
post-processing with ideal error correction. We consider both
Alice-to-Bob and Bob-to-Alice reconciliation. For
each key-generation input pair $(x,y)$, the
Devetak--Winter expressions provide achievable
rates~\cite{Devetak2005}
\begin{align}
r_{A\to B}^{xy}(P)
&=
\bigl[
h_A^x(P)-H(A|B)_{xy}
\bigr]_+,
\label{eq:DW_AB}\\
r_{B\to A}^{xy}(P)
&=
\bigl[
h_B^y(P)-H(B|A)_{xy}
\bigr]_+,
\label{eq:DW_BA}
\end{align}
where $[z]_+=\max\{0,z\}$ and
\begin{align*}
h_A^x(P)
&=
\inf_{\mathcal{C}(P)}
H(A|E,X=x),\\
h_B^y(P)
&=
\inf_{\mathcal{C}(P)}
H(B|E,Y=y).
\end{align*}
Here, $\mathcal{C}(P)$ denotes the set of all quantum
realizations compatible with the full observed
correlation $P$.

The conditional von Neumann entropies quantify Eve's
uncertainty about Alice's and Bob's measurement
outcomes, respectively. The conditional Shannon
entropies $H(A|B)_{xy}$ and $H(B|A)_{xy}$ are evaluated
from $P(a,b|x,y)$ and quantify the ideal information
reconciliation costs in the two directions.
A positive achievable rate certifies asymptotically
secure key generation under the stated assumptions.
To obtain the largest certified key rate, we maximize over
the key-generation input pair and reconciliation direction:
\begin{equation}
r_{\mathrm{DW}}(P)
=
\max_{x,y\in\{0,1\}}
\left\{
r_{A\to B}^{xy}(P),
r_{B\to A}^{xy}(P)
\right\}.
\end{equation}
A vanishing value of $r_{\mathrm{DW}}(P)$ indicates
that these Devetak--Winter expressions do not provide
a positive rate for any input pair or reconciliation
direction.

In this work, we use the BFF method~\cite{Brown2024}
to obtain device-independent lower bounds
$\underline{h}_{A,\mathrm{BFF}}^x(P)$ and
$\underline{h}_{B,\mathrm{BFF}}^y(P)$ on
$h_A^x(P)$ and $h_B^y(P)$, respectively, as detailed
in Appendix~A. The corresponding
key-rate certificates are
\begin{equation}
\label{bff_dw_both}
\begin{aligned}
r_{\mathrm{BFF},A\to B}^{xy}(P)
&=
\bigl[
\underline{h}_{A,\mathrm{BFF}}^x(P)
-H(A|B)_{xy}
\bigr]_+,\\
r_{\mathrm{BFF},B\to A}^{xy}(P)
&=
\bigl[
\underline{h}_{B,\mathrm{BFF}}^y(P)
-H(B|A)_{xy}
\bigr]_+.
\end{aligned}
\end{equation}
We define
\begin{equation}
r_{\mathrm{BFF}}(P)
=
\max_{x,y\in\{0,1\}}
\left\{
r_{\mathrm{BFF},A\to B}^{xy}(P),
r_{\mathrm{BFF},B\to A}^{xy}(P)
\right\}.
\label{bff_dw}
\end{equation}
The quadrature order and NPA relaxation level are
held fixed in this comparison. Since the BFF method
provides lower bounds, $r_{\mathrm{BFF}}(P)=0$
does not imply that the actual achievable key rate
vanishes. It indicates only that the chosen BFF
relaxation does not certify a positive rate.
Accordingly, we call a box useless under the BFF
criterion when $r_{\mathrm{BFF}}(P)=0$.

Formally, activation under the BFF criterion occurs
when a box $P$ satisfying $r_{\mathrm{BFF}}(P)=0$
yields a wired box
$P'=W(P^{\otimes n})$ with
$r_{\mathrm{BFF}}(P')>0$, where $P^{\otimes n}$
denotes $n$ independent copies of $P$.
Ulu et al.~\cite{Ulu2025PRL} recently demonstrated
key activation using two-copy wirings, with an
increase in the CHSH value accompanying the
activation. In what follows, we show that an
increase in maximal CHSH violation is not necessary
for activation under the BFF criterion: the wired
correlation has a positive key-rate certificate
despite a strictly lower maximal CHSH value.
\section{Key activation despite dilution of CHSH nonlocality}
\label{sec:mainresult}

We consider the family of quantum correlations
\begin{equation}
P = qQ_\theta + \ell D_1 + h D_0, \qquad q + h + \ell = 1, \quad q, h, \ell \geq 0,
\label{eq:family}
\end{equation}
where $Q_\theta$ is the two-qubit quantum behavior associated with the tilted-CHSH self-testing correlation of Bamps and Pironio \cite{Bamps2015}, $D_0$ and $D_1$ are deterministic boxes with $D_j(ab|xy) = \delta_{a,j}\delta_{b,j}$, and the mixing weights satisfy $q + h + \ell = 1$. The behavior $Q_\theta$ is generated by the state $|\psi_\theta\rangle = \cos\theta|00\rangle + \sin\theta|11\rangle$ with $\theta = \pi/11$, and measurement observables $A_0 = Z$, $A_1 = X$ for Alice, and for Bob
\begin{equation*}
B_0 = \frac{Z + sX}{d}, \qquad B_1 = \frac{Z - sX}{d},
\label{eq:Bob_meas}
\end{equation*}
where $s = \sin 2\theta$ and $d = \sqrt{1 + s^2}$. The maximal CHSH value of $P$ is
\begin{equation}
S_{\max}(P) = 2 + \delta q,
\label{eq:CHSH_P}
\end{equation}
where $\delta = S(Q_\theta) - 2 = 2d - 2 \approx 0.273580$. The BFF key-rate lower bound $r_{\mathrm{BFF}}(P)$ is
obtained from Eq.~\eqref{bff_dw} by maximizing over all key-generation input pairs and both reconciliation directions. At every numerically evaluated point in the parameter region of interest, $r_{\mathrm{BFF}}(P)=0$: for all input pairs $(x,y)$, $\underline{h}_{A,\mathrm{BFF}}^x(P)\leq H(A|B)_{xy}$ and $\underline{h}_{B,\mathrm{BFF}}^y(P)\leq H(B|A)_{xy}$.
Thus, the BFF relaxation at NPA level $3$ with $12$ Gauss--Radau quadrature nodes yields a zero single-copy key-rate certificate in both reconciliation directions at every evaluated point. 
\begin{figure}[t!]
    \centering
    \includegraphics[width=0.9\linewidth]{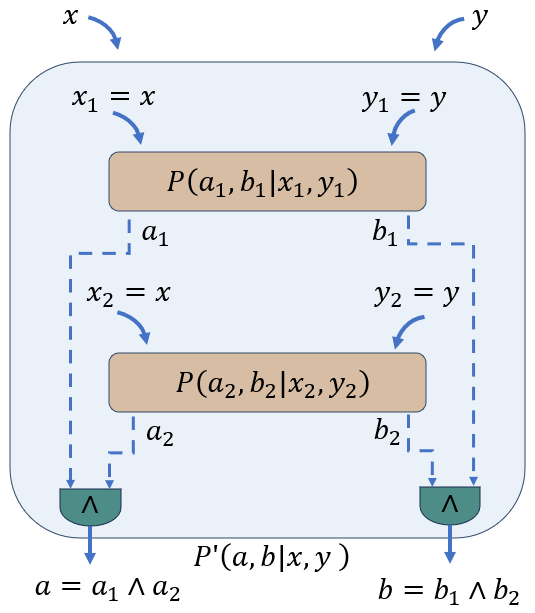}
    \caption{Schematic diagram of the two-copy AND--AND wiring. Alice and Bob feed their respective inputs, $x$ and $y$, into both copies of the correlation $P$. Their final outputs are obtained by taking the logical AND of the corresponding outcomes from the two copies, i.e., $a = a_1 \land a_2$ and $b = b_1 \land b_2$, respectively.}
    \label{fig1}
\end{figure}

We now wire two independent copies of $P$ via AND-AND wiring: Alice sets $x_1 = x_2 = x$ and $a = a_1 \wedge a_2$, and Bob sets $y_1 = y_2 = y$ and $b = b_1 \wedge b_2$ (see Fig.~\ref{fig1}). For AND-AND wiring $W_{A-A}$, the deterministic correlation box $D_1$ satisfies
\begin{equation}
W_{A-A}(D_1, \Tilde{P}) = W_{A-A}(\Tilde{P}, D_1) = \Tilde{P}
\label{eq:D1_identity}
\end{equation}
for any box $\Tilde{P}$, and is therefore $D_1$ is the identity element. On the other hand, the deterministic box $D_0$ satisfies
\begin{equation}
W_{A-A}(D_0, \Tilde{P}) = W_{A-A}(\Tilde{P}, D_0) = D_0
\label{eq:D0_absorbing}
\end{equation}
for any box $\Tilde{P}$, and is therefore the absorbing element. The wired correlation admits the closed-form decomposition
\begin{equation}
\begin{aligned}
    P' =& W(P,P) = q^2 R_\theta + 2q\ell\, Q_\theta + (2h - h^2)D_0 + \ell^2 D_1
\label{eq:P_wired}
\end{aligned}
\end{equation}
where $R_\theta = W(Q_\theta, Q_\theta)$ is the AND-AND wiring of two copies of $Q_\theta$.
The maximal CHSH value of the wired correlation $P'$ is 
\begin{align*}
    S(P')=&~q^2S(R_{\theta})+4qld+2(2h-h^2+l^2)\\
=&~2 + 2\delta q - \kappa q^2 - 2\delta qh~~~~~[\text{Substituting}~ l=1-q-h]
\end{align*}
 where $\kappa = 2\delta + 2 - S(R_\theta) \approx 0.528585 $. The decrease in CHSH under wiring is
\begin{equation}
S_{\max}(P) - S_{\max}(P') = q(\kappa q + 2\delta h - \delta).
\label{eq:CHSH_decrease}
\end{equation}
Strict positivity of this quantity requires $q>0$ and
$\kappa q+2\delta h-\delta>0$. Combining these conditions
with the probability constraints, the CHSH value strictly
decreases under AND--AND wiring, i.e.,
$S_{\max}(P')<S_{\max}(P)$, whenever
\begin{equation}
0<q\leq1,\qquad
0\leq h\leq1-q,\qquad
h>\frac{1}{2}-\frac{\kappa}{2\delta}q.
\label{chsh_decrease}
\end{equation}

\begin{figure*}[t]
    \centering
    \includegraphics[width=\linewidth]{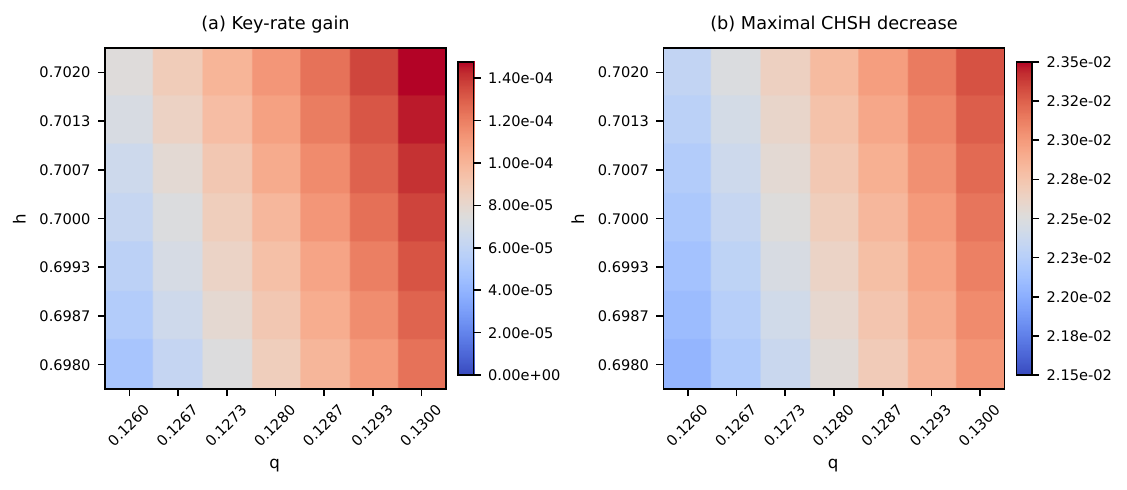}
    \caption{Numerical results on a $7\times7$ parameter grid within $0.126\leq q\leq0.130$ and $0.698\leq h\leq0.702$. (a) BFF-certified key rate per original copy, $r_{\mathrm{BFF}}(P')/2$, obtained by applying AND--AND wiring to two independent copies of $P$, with $r_{\mathrm{BFF}}(P)=0$ at all sampled points. (b) Corresponding decrease in the maximal CHSH value, $S_{\max}(P)-S_{\max}(P')$. Across the sampled points, larger decreases in the maximal CHSH value are associated with higher BFF-certified key rates per original copy.}
    \label{fig:gain_chsh_grid}
\end{figure*}

We numerically observe key activation at randomly sampled points within the parameter region
\begin{equation}
\begin{aligned}
0.126\leq q\leq&0.13,\qquad
0.698\leq h\leq0.702,\\
&\ell=1-q-h,
\end{aligned}
\label{eq:activation_region}
\end{equation}
which satisfies the CHSH-decrease condition in Eq.~\eqref{chsh_decrease}. All sampled points satisfy $r_{\mathrm{BFF}} (P)=0$ and $r_{\mathrm{BFF}}(P')\geq0.000096$ bits per wired round, corresponding to at least $0.000048$ bits per original copy of $P$. The results at the representative point $(q^*,h^*,\ell^*)=(0.129,0.7015,0.1695)$ are summarized in Table~\ref{tab:keyrate}. We also evaluated a $7\times7$ grid within the parameter window $0.126\leq q\leq0.130$ and
$0.698\leq h\leq0.702$. The detected BFF key-rate gain per original copy and the corresponding decrease in the maximal CHSH value is illustrated in Fig.~(\ref{fig:gain_chsh_grid}).
\begin{table}[]
\centering
\renewcommand{\arraystretch}{1.3}
\begin{tabular}{lcc}
\hline\hline
Quantity & $P$ & $P'$ \\
\hline
$S_{\max}$ & $2.035292$ & $2.012273$ \\[2pt]
$H(A|B)_{00}$ & $0.050996$ & $0.016357$ \\[2pt]
$\underline{h}_{A,\mathrm{BFF}}^0$ & $\geq 0.048307$ & $\geq 0.016611$ \\[2pt]
$H(B|A)_{00}$ & $0.065090$ & $0.027950$ \\[2pt]
$\underline{h}_{B,\mathrm{BFF}}^0$ & $\geq 0.058875$ & $\geq 0.020128$ \\[2pt]
$r_{\mathrm{BFF}}$ & $0$ & $\geq 0.000254$ \\[2pt]
Rate per copy & $0$ & $\geq 0.000127$ \\[2pt]
\hline
$S_{\max}(P) - S_{\max}(P')$ & \multicolumn{2}{c}{$\approx 0.023019$} \\[2pt]
$I_{0.09}(P') - M_{0.09}(P)$ & \multicolumn{2}{c}{$\approx 0.006458$} \\[2pt]
\hline\hline
\end{tabular}
\caption{BFF key-rate analysis at the representative point $(q^*,h^*,\ell^*)=(0.129,0.7015,0.1695)$. The table reports the CHSH values, BFF entropy bounds, information reconciliation costs, and key-rate certificates for both reconciliation directions, together with the decrease in maximal CHSH violation and the increase in the tilted-CHSH score. The single-copy correlation $P$ has a vanishing BFF key-rate certificate, whereas the wired correlation $P'$ has a strictly positive certificate despite a lower maximal CHSH value. For $\beta=0.09$, the tilted-CHSH score of $P'$ exceeds the maximum attainable from a single copy of $P$ under WCCPI.}
\label{tab:keyrate}
\end{table}
Both $H(A|B)_{00}$ and $\underline{h}_{A,\mathrm{BFF}}^0$ decrease under wiring, with $|\Delta H(A|B)_{00}| >|\Delta\underline{h}_{A,\mathrm{BFF}}^0|$. Thus, the reduction in the information reconciliation cost exceeds the decrease in the certified lower bound on Eve's uncertainty, resulting in a positive BFF key-rate certificate (see Eqs.~\eqref{bff_dw_both} and~\eqref{bff_dw}). This mechanism occurs despite a decrease in $S_{\max}$, in contrast to the CHSH increase accompanying activation in the scenario studied by Ulu et al.~\cite{Ulu2025PRL}. Thus, key activation under the BFF criterion is achieved despite the dilution of CHSH nonlocality.

\section{Resource behind DIQKD activation}
\label{sec:resource}
The central observation of this work is that the wired correlation $P'$ has a strictly higher BFF-certified key rate than $P$, despite having a strictly lower CHSH value (see Eqs.~\eqref{eq:CHSH_decrease} and~\eqref{chsh_decrease}). Thus, the CHSH value does not order these two correlations consistently with their BFF-certified cryptographic usefulness. One can ask the question  whether a tilted-CHSH inequality can exhibit a strictly higher violation for $P'$ than for $P$, despite the decrease in CHSH violation. We answer this question in the affirmative through an explicit construction.

We consider the tilted-CHSH functional $I_\beta(\Tilde{P}) = S(\Tilde{P}) + \beta\langle A_0\rangle_{\Tilde{P}}$. For the correlation $P$ the tilted-CHSH score $I_\beta(P) = S(P) + \beta\langle A_0\rangle_P$ evaluates to $I_\beta(P) = 2 + \delta q + \beta(qc + h - \ell),$ where $\delta = S(Q_\theta) - 2$ and $c=\cos{2\theta}$. To account for all free processing, we maximize
$I_\beta$ over all operations under WCCPI acting on a single copy of $P$. Within the parameter region considered, the resulting maximum is
\begin{equation}
\begin{aligned}
M_\beta(P)
&= \max_{\Lambda \in \mathrm{WCCPI}}
   I_\beta(\Lambda(P)) \\
&= \max\left\{
   2+\beta,\;
   2+\delta q+\beta(qc+\ell-h)
   \right\}.
\end{aligned}
\label{eq:Mbeta}
\end{equation}
The optimization over one-copy LOSR operations is detailed in Appendix~B. The wired correlation $P'$ has the CHSH score
$S(P')=2+2\delta q-\kappa q^2-2\delta qh$ and the marginal expectation $\langle A_0\rangle_{P'} =1-2[\ell+q(1-c)/2]^2$.
Its tilted-CHSH score is therefore
\begin{equation*}
I_\beta(P') = 2 + 2\delta q - \kappa q^2 - 2\delta qh + \beta\!\left[1 - 2\!\left(\ell + \frac{q}{2}(1-c)\right)^{\!2}\right],
\label{eq:Ibeta_wired}
\end{equation*}
where $c = \cos 2\theta$. For $\beta=0.09$, we find that $I_{0.09}(P') - M_{0.09}(P) \geq 0$ throughout the activation region (see Appendix B for details). At the representative point, $I_{0.09}(P') = 2.096458 > M_{0.09}(P) = 2.09$. Since $I_\beta(P') > M_\beta(P)$, it follows that $P' \notin \mathrm{WCCPI}(P)$: the resource activation from $P$ to $P'$ is genuine, and the tilted-CHSH functional with $\beta = 0.09$ serves as one explicit witness of this, detecting a structure that the standard CHSH value misses.

This naturally raises the question of whether the tilted-CHSH functional itself captures the resource relevant to key generation, or whether it merely witnesses the resource gap in this particular instance. To probe this, we check whether the tilted-CHSH functional with $\beta = 0.09$ can detect the activation demonstrated by Ulu et al.~\cite{Ulu2025PRL}. We find that both the initial and the wired correlation of Ulu et al. have tilted-CHSH values strictly below the local bound $2 + \beta$, so the witness fails entirely in that case. This shows that the tilted-CHSH functional with this particular $\beta$ is not a universal witness for key activation via wiring.

An interesting direction for future research is to investigate whether there exists a finite set of linear Bell inequalities that characterizes cryptographically useful nonlocal correlations. We leave this as an open question.

\section{Discussion}
\label{sec:discussion}

We have demonstrated that key activation via two-copy wiring can occur without nonlocality distillation, establishing a formal separation between the two phenomena over an open region of parameter space. Starting from a family of nonlocal correlations with vanishing BFF key rate, AND-AND wiring of two copies yields a strictly positive BFF key rate which is verified numerically over randomly chosen correlations in the activation region. The maximal CHSH value decreases throughout this region, demonstrating that BFF-certified key activation is compatible with the dilution of CHSH
nonlocality. This result shows that the CHSH value alone does not determine the cryptographic usefulness of a nonlocal correlation. Wiring can activate key generation through an unequal reduction in \(h_A^x\) and \(H(A|B)_{xy}\) (see Eq.~\eqref{bff_dw_both}), without requiring nonlocality distillation. As discussed in the introduction, earlier results \cite{Farkas2021,Farkas2024,Wooltorton2024} concern correlations with qualitatively different properties in the quantum set. In contrast, in our activation protocol, the parent correlation \(P\) and the wired correlation \(P'\) are relatively close to each other in the correlation space. Interestingly, even for such closely located correlations, the CHSH value fails to capture their cryptographic usefulness. While these results separate BFF-certified key activation from CHSH nonlocality distillation, they share the qualification noted by Ulu et al.~\cite{Ulu2025PRL}: the demonstrated activation concerns the BFF key-rate lower bound rather than the true key rate $r(P)$. It remains possible that $r(P)>0$ before wiring, while the chosen BFF relaxation yields a vanishing
single-copy certificate. An upper bound establishing $r(P)=0$ would demonstrate activation of the true key rate, whereas a stronger lower bound yielding a positive single-copy rate would establish that the observed activation depends on the certification method. Determining which possibility holds remains an open question for future work. We also discussed this phenomenon from a nonlocal resource-theoretic perspective, showing that the wired correlation constitutes a strictly superior resource as witnessed by a tilted-CHSH functional.

Several directions merit further investigation. On the technical side, it is natural to ask whether genuine multicopy wiring offer advantage in key activation. Specifically, whether there exist correlations for which no wiring reducible to a concatenation of two-copy wirings can activate key, yet a genuinely irreducible three-copy wiring \cite{Eftaxias2023} does. On the conceptual side, our resource-theoretic analysis shows that the tilted-CHSH functional detects the resource increase from $P$ to $P'$ that plain CHSH was unable to detect. Whether the cryptographic usefulness of nonlocal correlations can be fully characterized by a finite collection of Bell expressions remains open. A negative answer would motivate the study of infinite families of Bell witnesses or nonlinear characterizations, potentially revealing a richer resource structure
underlying device-independent cryptography.
\section{AI Statement}
The problem was conceived and principal results were obtained by the authors. The large language model OpenAI (GPT-6.2) and Claude (Anthropic) was used to assist with modifying the Python script, improving the presentation of the manuscript, and checking the numerical thresholds. The authors take full responsibility for the content of the manuscript.
\section{Acknowledgement}
SBG acknowledges the financial support through the National Quantum Mission (NQM) of the Department of Science and Technology, Government of India. R.A. acknowledges financial support from the National Science and Technology Council, Taiwan(Grants No.112-2628M-006-007-MY4 and 114-2811-M-006-069-MY2). RKP acknowledges support from the European Union (CHIST-ERA MoDIC) and from the National Research, Development and Innovation Office (NKFIH) under Grant Nos.~2023-1.2.1-ERA\_NET-2023-00009.

\begin{thebibliography}{37}%
\makeatletter
\providecommand \@ifxundefined [1]{%
 \@ifx{#1\undefined}
}%
\providecommand \@ifnum [1]{%
 \ifnum #1\expandafter \@firstoftwo
 \else \expandafter \@secondoftwo
 \fi
}%
\providecommand \@ifx [1]{%
 \ifx #1\expandafter \@firstoftwo
 \else \expandafter \@secondoftwo
 \fi
}%
\providecommand \natexlab [1]{#1}%
\providecommand \enquote  [1]{``#1''}%
\providecommand \bibnamefont  [1]{#1}%
\providecommand \bibfnamefont [1]{#1}%
\providecommand \citenamefont [1]{#1}%
\providecommand \href@noop [0]{\@secondoftwo}%
\providecommand \href [0]{\begingroup \@sanitize@url \@href}%
\providecommand \@href[1]{\@@startlink{#1}\@@href}%
\providecommand \@@href[1]{\endgroup#1\@@endlink}%
\providecommand \@sanitize@url [0]{\catcode `\\12\catcode `\$12\catcode `\&12\catcode `\#12\catcode `\^12\catcode `\_12\catcode `\%12\relax}%
\providecommand \@@startlink[1]{}%
\providecommand \@@endlink[0]{}%
\providecommand \url  [0]{\begingroup\@sanitize@url \@url }%
\providecommand \@url [1]{\endgroup\@href {#1}{\urlprefix }}%
\providecommand \urlprefix  [0]{URL }%
\providecommand \Eprint [0]{\href }%
\providecommand \doibase [0]{https://doi.org/}%
\providecommand \selectlanguage [0]{\@gobble}%
\providecommand \bibinfo  [0]{\@secondoftwo}%
\providecommand \bibfield  [0]{\@secondoftwo}%
\providecommand \translation [1]{[#1]}%
\providecommand \BibitemOpen [0]{}%
\providecommand \bibitemStop [0]{}%
\providecommand \bibitemNoStop [0]{.\EOS\space}%
\providecommand \EOS [0]{\spacefactor3000\relax}%
\providecommand \BibitemShut  [1]{\csname bibitem#1\endcsname}%
\let\auto@bib@innerbib\@empty
\bibitem [{\citenamefont {Bell}(1964)}]{Bell1964}%
  \BibitemOpen
  \bibfield  {author} {\bibinfo {author} {\bibfnamefont {J.~S.}\ \bibnamefont {Bell}},\ }\bibfield  {title} {\bibinfo {title} {{On the Einstein Podolsky Rosen paradox}},\ }\href {https://doi.org/10.1103/physicsphysiquefizika.1.195} {\bibfield  {journal} {\bibinfo  {journal} {Physics Physique Fizika}\ }\textbf {\bibinfo {volume} {1}},\ \bibinfo {pages} {195–200} (\bibinfo {year} {1964})}\BibitemShut {NoStop}%
\bibitem [{\citenamefont {Brunner}\ \emph {et~al.}(2014)\citenamefont {Brunner}, \citenamefont {Cavalcanti}, \citenamefont {Pironio}, \citenamefont {Scarani},\ and\ \citenamefont {Wehner}}]{Brunner2014}%
  \BibitemOpen
  \bibfield  {author} {\bibinfo {author} {\bibfnamefont {N.}~\bibnamefont {Brunner}}, \bibinfo {author} {\bibfnamefont {D.}~\bibnamefont {Cavalcanti}}, \bibinfo {author} {\bibfnamefont {S.}~\bibnamefont {Pironio}}, \bibinfo {author} {\bibfnamefont {V.}~\bibnamefont {Scarani}},\ and\ \bibinfo {author} {\bibfnamefont {S.}~\bibnamefont {Wehner}},\ }\bibfield  {title} {\bibinfo {title} {Bell nonlocality},\ }\href {https://doi.org/10.1103/revmodphys.86.419} {\bibfield  {journal} {\bibinfo  {journal} {Reviews of Modern Physics}\ }\textbf {\bibinfo {volume} {86}},\ \bibinfo {pages} {419–478} (\bibinfo {year} {2014})}\BibitemShut {NoStop}%
\bibitem [{\citenamefont {Buhrman}\ \emph {et~al.}(2010)\citenamefont {Buhrman}, \citenamefont {Cleve}, \citenamefont {Massar},\ and\ \citenamefont {de~Wolf}}]{Buhrman2010}%
  \BibitemOpen
  \bibfield  {author} {\bibinfo {author} {\bibfnamefont {H.}~\bibnamefont {Buhrman}}, \bibinfo {author} {\bibfnamefont {R.}~\bibnamefont {Cleve}}, \bibinfo {author} {\bibfnamefont {S.}~\bibnamefont {Massar}},\ and\ \bibinfo {author} {\bibfnamefont {R.}~\bibnamefont {de~Wolf}},\ }\bibfield  {title} {\bibinfo {title} {Nonlocality and communication complexity},\ }\href {https://doi.org/10.1103/RevModPhys.82.665} {\bibfield  {journal} {\bibinfo  {journal} {Rev. Mod. Phys.}\ }\textbf {\bibinfo {volume} {82}},\ \bibinfo {pages} {665} (\bibinfo {year} {2010})}\BibitemShut {NoStop}%
\bibitem [{\citenamefont {Ekert}(1991)}]{Ekert1991}%
  \BibitemOpen
  \bibfield  {author} {\bibinfo {author} {\bibfnamefont {A.~K.}\ \bibnamefont {Ekert}},\ }\bibfield  {title} {\bibinfo {title} {Quantum cryptography based on bell’s theorem},\ }\href {https://doi.org/10.1103/physrevlett.67.661} {\bibfield  {journal} {\bibinfo  {journal} {Physical Review Letters}\ }\textbf {\bibinfo {volume} {67}},\ \bibinfo {pages} {661–663} (\bibinfo {year} {1991})}\BibitemShut {NoStop}%
\bibitem [{\citenamefont {Barrett}\ \emph {et~al.}(2005)\citenamefont {Barrett}, \citenamefont {Hardy},\ and\ \citenamefont {Kent}}]{Barrett2005a}%
  \BibitemOpen
  \bibfield  {author} {\bibinfo {author} {\bibfnamefont {J.}~\bibnamefont {Barrett}}, \bibinfo {author} {\bibfnamefont {L.}~\bibnamefont {Hardy}},\ and\ \bibinfo {author} {\bibfnamefont {A.}~\bibnamefont {Kent}},\ }\bibfield  {title} {\bibinfo {title} {No signaling and quantum key distribution},\ }\href {http://dx.doi.org/10.1103/PhysRevLett.95.010503} {\bibfield  {journal} {\bibinfo  {journal} {Physical Review Letters}\ }\textbf {\bibinfo {volume} {95}} (\bibinfo {year} {2005})}\BibitemShut {NoStop}%
\bibitem [{\citenamefont {Acín}\ \emph {et~al.}(2006)\citenamefont {Acín}, \citenamefont {Gisin},\ and\ \citenamefont {Masanes}}]{Acin2006}%
  \BibitemOpen
  \bibfield  {author} {\bibinfo {author} {\bibfnamefont {A.}~\bibnamefont {Acín}}, \bibinfo {author} {\bibfnamefont {N.}~\bibnamefont {Gisin}},\ and\ \bibinfo {author} {\bibfnamefont {L.}~\bibnamefont {Masanes}},\ }\bibfield  {title} {\bibinfo {title} {{From Bell’s Theorem to Secure Quantum Key Distribution}},\ }\href {http://dx.doi.org/10.1103/PhysRevLett.97.120405} {\bibfield  {journal} {\bibinfo  {journal} {Physical Review Letters}\ }\textbf {\bibinfo {volume} {97}} (\bibinfo {year} {2006})}\BibitemShut {NoStop}%
\bibitem [{\citenamefont {Acín}\ \emph {et~al.}(2007)\citenamefont {Acín}, \citenamefont {Brunner}, \citenamefont {Gisin}, \citenamefont {Massar}, \citenamefont {Pironio},\ and\ \citenamefont {Scarani}}]{Acin2007}%
  \BibitemOpen
  \bibfield  {author} {\bibinfo {author} {\bibfnamefont {A.}~\bibnamefont {Acín}}, \bibinfo {author} {\bibfnamefont {N.}~\bibnamefont {Brunner}}, \bibinfo {author} {\bibfnamefont {N.}~\bibnamefont {Gisin}}, \bibinfo {author} {\bibfnamefont {S.}~\bibnamefont {Massar}}, \bibinfo {author} {\bibfnamefont {S.}~\bibnamefont {Pironio}},\ and\ \bibinfo {author} {\bibfnamefont {V.}~\bibnamefont {Scarani}},\ }\bibfield  {title} {\bibinfo {title} {{Device-Independent Security of Quantum Cryptography against Collective Attacks}},\ }\href {http://dx.doi.org/10.1103/PhysRevLett.98.230501} {\bibfield  {journal} {\bibinfo  {journal} {Physical Review Letters}\ }\textbf {\bibinfo {volume} {98}} (\bibinfo {year} {2007})}\BibitemShut {NoStop}%
\bibitem [{\citenamefont {Adhikary}\ and\ \citenamefont {Mandal}(2026)}]{Adhikary2026key}%
  \BibitemOpen
  \bibfield  {author} {\bibinfo {author} {\bibfnamefont {R.}~\bibnamefont {Adhikary}}\ and\ \bibinfo {author} {\bibfnamefont {M.}~\bibnamefont {Mandal}},\ }\bibfield  {title} {\bibinfo {title} {Multipartite hardy paradox unlocks device-independent key sharing},\ }\href {https://doi.org/https://doi.org/10.1016/j.physleta.2026.131684} {\bibfield  {journal} {\bibinfo  {journal} {Physics Letters A}\ }\textbf {\bibinfo {volume} {586}},\ \bibinfo {pages} {131684} (\bibinfo {year} {2026})}\BibitemShut {NoStop}%
\bibitem [{\citenamefont {Pironio}\ \emph {et~al.}(2010)\citenamefont {Pironio}, \citenamefont {Acín}, \citenamefont {Massar}, \citenamefont {de~la Giroday}, \citenamefont {Matsukevich}, \citenamefont {Maunz}, \citenamefont {Olmschenk}, \citenamefont {Hayes}, \citenamefont {Luo}, \citenamefont {Manning},\ and\ \citenamefont {Monroe}}]{Pironio2010}%
  \BibitemOpen
  \bibfield  {author} {\bibinfo {author} {\bibfnamefont {S.}~\bibnamefont {Pironio}}, \bibinfo {author} {\bibfnamefont {A.}~\bibnamefont {Acín}}, \bibinfo {author} {\bibfnamefont {S.}~\bibnamefont {Massar}}, \bibinfo {author} {\bibfnamefont {A.~B.}\ \bibnamefont {de~la Giroday}}, \bibinfo {author} {\bibfnamefont {D.~N.}\ \bibnamefont {Matsukevich}}, \bibinfo {author} {\bibfnamefont {P.}~\bibnamefont {Maunz}}, \bibinfo {author} {\bibfnamefont {S.}~\bibnamefont {Olmschenk}}, \bibinfo {author} {\bibfnamefont {D.}~\bibnamefont {Hayes}}, \bibinfo {author} {\bibfnamefont {L.}~\bibnamefont {Luo}}, \bibinfo {author} {\bibfnamefont {T.~A.}\ \bibnamefont {Manning}},\ and\ \bibinfo {author} {\bibfnamefont {C.}~\bibnamefont {Monroe}},\ }\bibfield  {title} {\bibinfo {title} {{Random numbers certified by Bell’s theorem}},\ }\href {http://dx.doi.org/10.1038/nature09008} {\bibfield  {journal} {\bibinfo  {journal} {Nature}\ }\textbf {\bibinfo {volume} {464}},\ \bibinfo {pages} {1021–1024} (\bibinfo {year}
  {2010})}\BibitemShut {NoStop}%
\bibitem [{\citenamefont {Colbeck}\ and\ \citenamefont {Renner}(2012)}]{Colbeck2012}%
  \BibitemOpen
  \bibfield  {author} {\bibinfo {author} {\bibfnamefont {R.}~\bibnamefont {Colbeck}}\ and\ \bibinfo {author} {\bibfnamefont {R.}~\bibnamefont {Renner}},\ }\bibfield  {title} {\bibinfo {title} {Free randomness can be amplified},\ }\href {http://dx.doi.org/10.1038/nphys2300} {\bibfield  {journal} {\bibinfo  {journal} {Nature Physics}\ }\textbf {\bibinfo {volume} {8}},\ \bibinfo {pages} {450–453} (\bibinfo {year} {2012})}\BibitemShut {NoStop}%
\bibitem [{\citenamefont {\v{S}upi\'c}\ and\ \citenamefont {Bowles}(2020)}]{supic2020}%
  \BibitemOpen
  \bibfield  {author} {\bibinfo {author} {\bibfnamefont {I.}~\bibnamefont {\v{S}upi\'c}}\ and\ \bibinfo {author} {\bibfnamefont {J.}~\bibnamefont {Bowles}},\ }\bibfield  {title} {\bibinfo {title} {Self-testing of quantum systems: a review},\ }\href {https://doi.org/10.22331/q-2020-09-30-337} {\bibfield  {journal} {\bibinfo  {journal} {Quantum}\ }\textbf {\bibinfo {volume} {4}},\ \bibinfo {pages} {337} (\bibinfo {year} {2020})}\BibitemShut {NoStop}%
\bibitem [{\citenamefont {Adhikary}\ \emph {et~al.}(2024)\citenamefont {Adhikary}, \citenamefont {Mishra},\ and\ \citenamefont {Rahaman}}]{adhikary2024self}%
  \BibitemOpen
  \bibfield  {author} {\bibinfo {author} {\bibfnamefont {R.}~\bibnamefont {Adhikary}}, \bibinfo {author} {\bibfnamefont {A.}~\bibnamefont {Mishra}},\ and\ \bibinfo {author} {\bibfnamefont {R.}~\bibnamefont {Rahaman}},\ }\bibfield  {title} {\bibinfo {title} {Self-testing of genuine multipartite entangled states without network assistance},\ }\href {https://doi.org/10.1103/PhysRevA.110.L010401} {\bibfield  {journal} {\bibinfo  {journal} {Phys. Rev. A}\ }\textbf {\bibinfo {volume} {110}},\ \bibinfo {pages} {L010401} (\bibinfo {year} {2024})}\BibitemShut {NoStop}%
\bibitem [{\citenamefont {Adhikary}(2024)}]{adhikary2024self1}%
  \BibitemOpen
  \bibfield  {author} {\bibinfo {author} {\bibfnamefont {R.}~\bibnamefont {Adhikary}},\ }\bibfield  {title} {\bibinfo {title} {Self-testing of genuine multipartite non-local and non-maximally entangled states},\ }\href {https://doi.org/https://doi.org/10.1016/j.physleta.2024.129731} {\bibfield  {journal} {\bibinfo  {journal} {Physics Letters A}\ }\textbf {\bibinfo {volume} {520}},\ \bibinfo {pages} {129731} (\bibinfo {year} {2024})}\BibitemShut {NoStop}%
\bibitem [{\citenamefont {Balanz{\'o}-Juand{\'o}}\ \emph {et~al.}(2026)\citenamefont {Balanz{\'o}-Juand{\'o}}, \citenamefont {Coladangelo}, \citenamefont {Augusiak}, \citenamefont {Ac{\'i}n},\ and\ \citenamefont {{\v{S}}upi{\'c}}}]{Balanzo-Juando2026}%
  \BibitemOpen
  \bibfield  {author} {\bibinfo {author} {\bibfnamefont {M.}~\bibnamefont {Balanz{\'o}-Juand{\'o}}}, \bibinfo {author} {\bibfnamefont {A.}~\bibnamefont {Coladangelo}}, \bibinfo {author} {\bibfnamefont {R.}~\bibnamefont {Augusiak}}, \bibinfo {author} {\bibfnamefont {A.}~\bibnamefont {Ac{\'i}n}},\ and\ \bibinfo {author} {\bibfnamefont {I.}~\bibnamefont {{\v{S}}upi{\'c}}},\ }\bibfield  {title} {\bibinfo {title} {All pure multipartite entangled states of qubits can be self-tested},\ }\href {https://doi.org/10.1038/s41467-026-70829-x} {\bibfield  {journal} {\bibinfo  {journal} {Nature Communications}\ }\textbf {\bibinfo {volume} {17}},\ \bibinfo {pages} {4463} (\bibinfo {year} {2026})}\BibitemShut {NoStop}%
\bibitem [{\citenamefont {Farkas}\ \emph {et~al.}(2021)\citenamefont {Farkas}, \citenamefont {Balanzó-Juandó}, \citenamefont {Łukanowski}, \citenamefont {Kołodyński},\ and\ \citenamefont {Acín}}]{Farkas2021}%
  \BibitemOpen
  \bibfield  {author} {\bibinfo {author} {\bibfnamefont {M.}~\bibnamefont {Farkas}}, \bibinfo {author} {\bibfnamefont {M.}~\bibnamefont {Balanzó-Juandó}}, \bibinfo {author} {\bibfnamefont {K.}~\bibnamefont {Łukanowski}}, \bibinfo {author} {\bibfnamefont {J.}~\bibnamefont {Kołodyński}},\ and\ \bibinfo {author} {\bibfnamefont {A.}~\bibnamefont {Acín}},\ }\bibfield  {title} {\bibinfo {title} {{Bell Nonlocality Is Not Sufficient for the Security of Standard Device-Independent Quantum Key Distribution Protocols}},\ }\href {http://dx.doi.org/10.1103/PhysRevLett.127.050503} {\bibfield  {journal} {\bibinfo  {journal} {Physical Review Letters}\ }\textbf {\bibinfo {volume} {127}} (\bibinfo {year} {2021})}\BibitemShut {NoStop}%
\bibitem [{\citenamefont {Farkas}(2024)}]{Farkas2024}%
  \BibitemOpen
  \bibfield  {author} {\bibinfo {author} {\bibfnamefont {M.}~\bibnamefont {Farkas}},\ }\bibfield  {title} {\bibinfo {title} {{Unbounded Device-Independent Quantum Key Rates from Arbitrarily Small Nonlocality}},\ }\href {http://dx.doi.org/10.1103/PhysRevLett.132.210803} {\bibfield  {journal} {\bibinfo  {journal} {Physical Review Letters}\ }\textbf {\bibinfo {volume} {132}} (\bibinfo {year} {2024})}\BibitemShut {NoStop}%
\bibitem [{\citenamefont {Wooltorton}\ \emph {et~al.}(2024)\citenamefont {Wooltorton}, \citenamefont {Brown},\ and\ \citenamefont {Colbeck}}]{Wooltorton2024}%
  \BibitemOpen
  \bibfield  {author} {\bibinfo {author} {\bibfnamefont {L.}~\bibnamefont {Wooltorton}}, \bibinfo {author} {\bibfnamefont {P.}~\bibnamefont {Brown}},\ and\ \bibinfo {author} {\bibfnamefont {R.}~\bibnamefont {Colbeck}},\ }\bibfield  {title} {\bibinfo {title} {{Device-Independent Quantum Key Distribution with Arbitrarily Small Nonlocality}},\ }\href {http://dx.doi.org/10.1103/PhysRevLett.132.210802} {\bibfield  {journal} {\bibinfo  {journal} {Physical Review Letters}\ }\textbf {\bibinfo {volume} {132}} (\bibinfo {year} {2024})}\BibitemShut {NoStop}%
\bibitem [{\citenamefont {Forster}\ \emph {et~al.}(2009)\citenamefont {Forster}, \citenamefont {Winkler},\ and\ \citenamefont {Wolf}}]{Forster2009}%
  \BibitemOpen
  \bibfield  {author} {\bibinfo {author} {\bibfnamefont {M.}~\bibnamefont {Forster}}, \bibinfo {author} {\bibfnamefont {S.}~\bibnamefont {Winkler}},\ and\ \bibinfo {author} {\bibfnamefont {S.}~\bibnamefont {Wolf}},\ }\bibfield  {title} {\bibinfo {title} {{Distilling Nonlocality}},\ }\href {http://dx.doi.org/10.1103/PhysRevLett.102.120401} {\bibfield  {journal} {\bibinfo  {journal} {Physical Review Letters}\ }\textbf {\bibinfo {volume} {102}} (\bibinfo {year} {2009})}\BibitemShut {NoStop}%
\bibitem [{\citenamefont {Brunner}\ and\ \citenamefont {Skrzypczyk}(2009)}]{Brunner2009}%
  \BibitemOpen
  \bibfield  {author} {\bibinfo {author} {\bibfnamefont {N.}~\bibnamefont {Brunner}}\ and\ \bibinfo {author} {\bibfnamefont {P.}~\bibnamefont {Skrzypczyk}},\ }\bibfield  {title} {\bibinfo {title} {{Nonlocality Distillation and Postquantum Theories with Trivial Communication Complexity}},\ }\href {http://dx.doi.org/10.1103/PhysRevLett.102.160403} {\bibfield  {journal} {\bibinfo  {journal} {Physical Review Letters}\ }\textbf {\bibinfo {volume} {102}} (\bibinfo {year} {2009})}\BibitemShut {NoStop}%
\bibitem [{\citenamefont {Eftaxias}\ \emph {et~al.}(2023)\citenamefont {Eftaxias}, \citenamefont {Weilenmann},\ and\ \citenamefont {Colbeck}}]{Eftaxias2023}%
  \BibitemOpen
  \bibfield  {author} {\bibinfo {author} {\bibfnamefont {G.}~\bibnamefont {Eftaxias}}, \bibinfo {author} {\bibfnamefont {M.}~\bibnamefont {Weilenmann}},\ and\ \bibinfo {author} {\bibfnamefont {R.}~\bibnamefont {Colbeck}},\ }\bibfield  {title} {\bibinfo {title} {{Advantages of Multicopy Nonlocality Distillation and Its Application to Minimizing Communication Complexity}},\ }\href {http://dx.doi.org/10.1103/PhysRevLett.130.100201} {\bibfield  {journal} {\bibinfo  {journal} {Physical Review Letters}\ }\textbf {\bibinfo {volume} {130}} (\bibinfo {year} {2023})}\BibitemShut {NoStop}%
\bibitem [{\citenamefont {Naik}\ \emph {et~al.}(2023)\citenamefont {Naik}, \citenamefont {Sidhardh}, \citenamefont {Sen}, \citenamefont {Roy}, \citenamefont {Rai},\ and\ \citenamefont {Banik}}]{Naik2023}%
  \BibitemOpen
  \bibfield  {author} {\bibinfo {author} {\bibfnamefont {S.~G.}\ \bibnamefont {Naik}}, \bibinfo {author} {\bibfnamefont {G.~L.}\ \bibnamefont {Sidhardh}}, \bibinfo {author} {\bibfnamefont {S.}~\bibnamefont {Sen}}, \bibinfo {author} {\bibfnamefont {A.}~\bibnamefont {Roy}}, \bibinfo {author} {\bibfnamefont {A.}~\bibnamefont {Rai}},\ and\ \bibinfo {author} {\bibfnamefont {M.}~\bibnamefont {Banik}},\ }\bibfield  {title} {\bibinfo {title} {{Distilling Nonlocality in Quantum Correlations}},\ }\href {http://dx.doi.org/10.1103/PhysRevLett.130.220201} {\bibfield  {journal} {\bibinfo  {journal} {Physical Review Letters}\ }\textbf {\bibinfo {volume} {130}} (\bibinfo {year} {2023})}\BibitemShut {NoStop}%
\bibitem [{\citenamefont {Ulu}\ \emph {et~al.}(2025)\citenamefont {Ulu}, \citenamefont {Brunner},\ and\ \citenamefont {Weilenmann}}]{Ulu2025PRL}%
  \BibitemOpen
  \bibfield  {author} {\bibinfo {author} {\bibfnamefont {B.}~\bibnamefont {Ulu}}, \bibinfo {author} {\bibfnamefont {N.}~\bibnamefont {Brunner}},\ and\ \bibinfo {author} {\bibfnamefont {M.}~\bibnamefont {Weilenmann}},\ }\bibfield  {title} {\bibinfo {title} {{Device-Independent Quantum Key Activation}},\ }\href {http://dx.doi.org/10.1103/f8jc-q1kg} {\bibfield  {journal} {\bibinfo  {journal} {Physical Review Letters}\ }\textbf {\bibinfo {volume} {135}} (\bibinfo {year} {2025})}\BibitemShut {NoStop}%
\bibitem [{\citenamefont {Brown}\ \emph {et~al.}(2024)\citenamefont {Brown}, \citenamefont {Fawzi},\ and\ \citenamefont {Fawzi}}]{Brown2024}%
  \BibitemOpen
  \bibfield  {author} {\bibinfo {author} {\bibfnamefont {P.}~\bibnamefont {Brown}}, \bibinfo {author} {\bibfnamefont {H.}~\bibnamefont {Fawzi}},\ and\ \bibinfo {author} {\bibfnamefont {O.}~\bibnamefont {Fawzi}},\ }\bibfield  {title} {\bibinfo {title} {Device-independent lower bounds on the conditional von neumann entropy},\ }\href {http://dx.doi.org/10.22331/q-2024-08-27-1445} {\bibfield  {journal} {\bibinfo  {journal} {Quantum}\ }\textbf {\bibinfo {volume} {8}},\ \bibinfo {pages} {1445} (\bibinfo {year} {2024})}\BibitemShut {NoStop}%
\bibitem [{\citenamefont {Bamps}\ and\ \citenamefont {Pironio}(2015)}]{Bamps2015}%
  \BibitemOpen
  \bibfield  {author} {\bibinfo {author} {\bibfnamefont {C.}~\bibnamefont {Bamps}}\ and\ \bibinfo {author} {\bibfnamefont {S.}~\bibnamefont {Pironio}},\ }\bibfield  {title} {\bibinfo {title} {{Sum-of-squares decompositions for a family of Clauser-Horne-Shimony-Holt-like inequalities and their application to self-testing}},\ }\href {http://dx.doi.org/10.1103/PhysRevA.91.052111} {\bibfield  {journal} {\bibinfo  {journal} {Physical Review A}\ }\textbf {\bibinfo {volume} {91}} (\bibinfo {year} {2015})}\BibitemShut {NoStop}%
\bibitem [{\citenamefont {Acín}\ \emph {et~al.}(2012)\citenamefont {Acín}, \citenamefont {Massar},\ and\ \citenamefont {Pironio}}]{Acin2012}%
  \BibitemOpen
  \bibfield  {author} {\bibinfo {author} {\bibfnamefont {A.}~\bibnamefont {Acín}}, \bibinfo {author} {\bibfnamefont {S.}~\bibnamefont {Massar}},\ and\ \bibinfo {author} {\bibfnamefont {S.}~\bibnamefont {Pironio}},\ }\bibfield  {title} {\bibinfo {title} {{Randomness versus Nonlocality and Entanglement}},\ }\href {http://dx.doi.org/10.1103/PhysRevLett.108.100402} {\bibfield  {journal} {\bibinfo  {journal} {Physical Review Letters}\ }\textbf {\bibinfo {volume} {108}} (\bibinfo {year} {2012})}\BibitemShut {NoStop}%
\bibitem [{\citenamefont {Brukner}\ \emph {et~al.}(2004)\citenamefont {Brukner}, \citenamefont {{\.{Z}}ukowski}, \citenamefont {Pan},\ and\ \citenamefont {Zeilinger}}]{Brukner2004}%
  \BibitemOpen
  \bibfield  {author} {\bibinfo {author} {\bibfnamefont {{\v{C}}.}~\bibnamefont {Brukner}}, \bibinfo {author} {\bibfnamefont {M.}~\bibnamefont {{\.{Z}}ukowski}}, \bibinfo {author} {\bibfnamefont {J.-W.}\ \bibnamefont {Pan}},\ and\ \bibinfo {author} {\bibfnamefont {A.}~\bibnamefont {Zeilinger}},\ }\bibfield  {title} {\bibinfo {title} {{Bell’s Inequalities and Quantum Communication Complexity}},\ }\href {http://dx.doi.org/10.1103/PhysRevLett.92.127901} {\bibfield  {journal} {\bibinfo  {journal} {Physical Review Letters}\ }\textbf {\bibinfo {volume} {92}} (\bibinfo {year} {2004})}\BibitemShut {NoStop}%
\bibitem [{\citenamefont {Alimuddin}\ \emph {et~al.}(2023)\citenamefont {Alimuddin}, \citenamefont {Chakraborty}, \citenamefont {Sidhardh}, \citenamefont {Patra}, \citenamefont {Sen}, \citenamefont {Chowdhury}, \citenamefont {Naik},\ and\ \citenamefont {Banik}}]{Alimuddin2023}%
  \BibitemOpen
  \bibfield  {author} {\bibinfo {author} {\bibfnamefont {M.}~\bibnamefont {Alimuddin}}, \bibinfo {author} {\bibfnamefont {A.}~\bibnamefont {Chakraborty}}, \bibinfo {author} {\bibfnamefont {G.~L.}\ \bibnamefont {Sidhardh}}, \bibinfo {author} {\bibfnamefont {R.~K.}\ \bibnamefont {Patra}}, \bibinfo {author} {\bibfnamefont {S.}~\bibnamefont {Sen}}, \bibinfo {author} {\bibfnamefont {S.~R.}\ \bibnamefont {Chowdhury}}, \bibinfo {author} {\bibfnamefont {S.~G.}\ \bibnamefont {Naik}},\ and\ \bibinfo {author} {\bibfnamefont {M.}~\bibnamefont {Banik}},\ }\bibfield  {title} {\bibinfo {title} {{Advantage of Hardy’s nonlocal correlation in reverse zero-error channel coding}},\ }\href {http://dx.doi.org/10.1103/PhysRevA.108.052430} {\bibfield  {journal} {\bibinfo  {journal} {Physical Review A}\ }\textbf {\bibinfo {volume} {108}} (\bibinfo {year} {2023})}\BibitemShut {NoStop}%
\bibitem [{\citenamefont {Ghosh}\ \emph {et~al.}(2024)\citenamefont {Ghosh}, \citenamefont {Chowdhury}, \citenamefont {Kar}, \citenamefont {Roy}, \citenamefont {Guha},\ and\ \citenamefont {Banik}}]{Ghosh2024}%
  \BibitemOpen
  \bibfield  {author} {\bibinfo {author} {\bibfnamefont {S.~B.}\ \bibnamefont {Ghosh}}, \bibinfo {author} {\bibfnamefont {S.~R.}\ \bibnamefont {Chowdhury}}, \bibinfo {author} {\bibfnamefont {G.}~\bibnamefont {Kar}}, \bibinfo {author} {\bibfnamefont {A.}~\bibnamefont {Roy}}, \bibinfo {author} {\bibfnamefont {T.}~\bibnamefont {Guha}},\ and\ \bibinfo {author} {\bibfnamefont {M.}~\bibnamefont {Banik}},\ }\bibfield  {title} {\bibinfo {title} {{Quantum Nonlocality: Multicopy Resource Interconvertibility and Their Asymptotic Inequivalence}},\ }\href {http://dx.doi.org/10.1103/PhysRevLett.132.250205} {\bibfield  {journal} {\bibinfo  {journal} {Physical Review Letters}\ }\textbf {\bibinfo {volume} {132}} (\bibinfo {year} {2024})}\BibitemShut {NoStop}%
\bibitem [{\citenamefont {Cirel’son}(1980)}]{Cirelson1980}%
  \BibitemOpen
  \bibfield  {author} {\bibinfo {author} {\bibfnamefont {B.~S.}\ \bibnamefont {Cirel’son}},\ }\bibfield  {title} {\bibinfo {title} {Quantum generalizations of bell’s inequality},\ }\href {https://doi.org/10.1007/bf00417500} {\bibfield  {journal} {\bibinfo  {journal} {Letters in Mathematical Physics}\ }\textbf {\bibinfo {volume} {4}},\ \bibinfo {pages} {93–100} (\bibinfo {year} {1980})}\BibitemShut {NoStop}%
\bibitem [{\citenamefont {Popescu}\ and\ \citenamefont {Rohrlich}(1994)}]{Popescu1994}%
  \BibitemOpen
  \bibfield  {author} {\bibinfo {author} {\bibfnamefont {S.}~\bibnamefont {Popescu}}\ and\ \bibinfo {author} {\bibfnamefont {D.}~\bibnamefont {Rohrlich}},\ }\bibfield  {title} {\bibinfo {title} {Quantum nonlocality as an axiom},\ }\href {https://doi.org/10.1007/bf02058098} {\bibfield  {journal} {\bibinfo  {journal} {Foundations of Physics}\ }\textbf {\bibinfo {volume} {24}},\ \bibinfo {pages} {379–385} (\bibinfo {year} {1994})}\BibitemShut {NoStop}%
\bibitem [{\citenamefont {Gallego}\ \emph {et~al.}(2012)\citenamefont {Gallego}, \citenamefont {W\"{u}rflinger}, \citenamefont {Acín},\ and\ \citenamefont {Navascués}}]{Gallego2012}%
  \BibitemOpen
  \bibfield  {author} {\bibinfo {author} {\bibfnamefont {R.}~\bibnamefont {Gallego}}, \bibinfo {author} {\bibfnamefont {L.~E.}\ \bibnamefont {W\"{u}rflinger}}, \bibinfo {author} {\bibfnamefont {A.}~\bibnamefont {Acín}},\ and\ \bibinfo {author} {\bibfnamefont {M.}~\bibnamefont {Navascués}},\ }\bibfield  {title} {\bibinfo {title} {{Operational Framework for Nonlocality}},\ }\href {http://dx.doi.org/10.1103/PhysRevLett.109.070401} {\bibfield  {journal} {\bibinfo  {journal} {Physical Review Letters}\ }\textbf {\bibinfo {volume} {109}} (\bibinfo {year} {2012})}\BibitemShut {NoStop}%
\bibitem [{\citenamefont {Gallego}\ and\ \citenamefont {Aolita}(2017)}]{Gallego2017}%
  \BibitemOpen
  \bibfield  {author} {\bibinfo {author} {\bibfnamefont {R.}~\bibnamefont {Gallego}}\ and\ \bibinfo {author} {\bibfnamefont {L.}~\bibnamefont {Aolita}},\ }\bibfield  {title} {\bibinfo {title} {Nonlocality free wirings and the distinguishability between bell boxes},\ }\href {http://dx.doi.org/10.1103/PhysRevA.95.032118} {\bibfield  {journal} {\bibinfo  {journal} {Physical Review A}\ }\textbf {\bibinfo {volume} {95}} (\bibinfo {year} {2017})}\BibitemShut {NoStop}%
\bibitem [{\citenamefont {Devetak}\ and\ \citenamefont {Winter}(2005)}]{Devetak2005}%
  \BibitemOpen
  \bibfield  {author} {\bibinfo {author} {\bibfnamefont {I.}~\bibnamefont {Devetak}}\ and\ \bibinfo {author} {\bibfnamefont {A.}~\bibnamefont {Winter}},\ }\bibfield  {title} {\bibinfo {title} {Distillation of secret key and entanglement from quantum states},\ }\href {http://dx.doi.org/10.1098/rspa.2004.1372} {\bibfield  {journal} {\bibinfo  {journal} {Proceedings of the Royal Society A: Mathematical, Physical and Engineering Sciences}\ }\textbf {\bibinfo {volume} {461}},\ \bibinfo {pages} {207–235} (\bibinfo {year} {2005})}\BibitemShut {NoStop}%
\bibitem [{\citenamefont {Ulu}(2025)}]{ulu_DIQKAcode}%
  \BibitemOpen
  \bibfield  {author} {\bibinfo {author} {\bibfnamefont {B.}~\bibnamefont {Ulu}},\ }\href {https://github.com/Bora-Ulu/DIQKA} {\bibinfo {title} {{DIQKA}}},\ \bibinfo {howpublished} {GitHub repository} (\bibinfo {year} {2025})\BibitemShut {NoStop}%
\bibitem [{\citenamefont {Wittek}(2015)}]{Wittek2015}%
  \BibitemOpen
  \bibfield  {author} {\bibinfo {author} {\bibfnamefont {P.}~\bibnamefont {Wittek}},\ }\bibfield  {title} {\bibinfo {title} {Algorithm 950: {Ncpol2sdpa}---sparse semidefinite programming relaxations for polynomial optimization problems of noncommuting variables},\ }\href {https://doi.org/10.1145/2699464} {\bibfield  {journal} {\bibinfo  {journal} {ACM Transactions on Mathematical Software}\ }\textbf {\bibinfo {volume} {41}},\ \bibinfo {pages} {21:1} (\bibinfo {year} {2015})}\BibitemShut {NoStop}%
\bibitem [{\citenamefont {Brown}()}]{BrownNcpol2sdpa}%
  \BibitemOpen
  \bibfield  {author} {\bibinfo {author} {\bibfnamefont {P.}~\bibnamefont {Brown}},\ }\href {https://github.com/peterjbrown519/ncpol2sdpa} {\bibinfo {title} {{ncpol2sdpa}: Fork of peter wittek's package}},\ \bibinfo {howpublished} {GitHub repository}\BibitemShut {NoStop}%
\bibitem [{\citenamefont {{MOSEK ApS}}()}]{MOSEK}%
  \BibitemOpen
  \bibfield  {author} {\bibinfo {author} {\bibnamefont {{MOSEK ApS}}},\ }\href {https://docs.mosek.com/10.1/pythonapi/index.html} {\bibinfo {title} {{MOSEK Optimizer API for Python}}}\BibitemShut {NoStop}%
\end{thebibliography}
%

\onecolumngrid
\begin{center}
    {\large\bfseries Appendix}
\end{center}
\twocolumngrid

\appendix

\section{Appendix~A: The Brown-Fawzi-Fawzi method for lower bounding key rate}\label{app:bff}
We consider a bipartite correlation $P(a,b\mid x,y)$ with two inputs and two outputs per party. Here, $x\in\mathcal{X}$ and $y\in\mathcal{Y}$ denote the inputs, and $a\in\mathcal{A}$ and $b\in\mathcal{B}$ denote the outputs of Alice and Bob, respectively, with $|\mathcal{X}|=|\mathcal{Y}|=|\mathcal{A}|=|\mathcal{B}|=2$.
A quantum realization of the observed correlation consists of a density operator $\rho_{ABE}\in\mathcal{D}(\mathcal{H}_A\otimes
\mathcal{H}_B\otimes\mathcal{H}_E)$ and local POVMs $\{M_a^x\}_a$ and $\{N_b^y\}_b$, for each input $x$ and $y$, such that
\begin{equation*}
P(a,b\mid x,y)=\operatorname{Tr}\!\left[\rho_{ABE}
\left(M_a^x\otimes N_b^y\otimes\mathbb{I}_E\right)\right].
\end{equation*}
Following Alice's measurement with input $x$, the classical--quantum state shared by her classical output register and Eve is
\begin{equation*}
\rho_{AE}^{x}=\sum_{a=0}^{1}|a\rangle\langle a|\otimes\rho_E^{a,x},
\end{equation*}
where $\rho_E^{a,x}=\operatorname{Tr}_{AB}\!\left[
\rho_{ABE}\left(M_a^x\otimes\mathbb{I}_B\otimes\mathbb{I}_E\right)\right]$ is Eve's subnormalized conditional state, satisfying
$\operatorname{Tr}\rho_E^{a,x}=P(a\mid x)$.

For a fixed quantum realization and key-generation input pair $(x^\star,y^\star)$, the Devetak--Winter expression for asymptotic key generation with ideal one-way error correction from Alice to Bob is
 $H(A\mid E)_{x^\star}-H(A\mid B)_{x^\star y^\star}$ \cite{Devetak2005}. Here, the first term is a conditional von Neumann entropy, whereas the second is a conditional Shannon entropy. The error-correction term is determined directly by the observed correlation:
\begin{equation*}
\begin{aligned}
H(A\mid B)_{x^\star y^\star} = -\sum_{a,b}p_{ab}\log_2\frac{p_{ab}}{p_B(b)},
\end{aligned}
\end{equation*}
where $p_{ab}=P(a,b\mid x^\star,y^\star)$ and
$p_B(b)=\sum_a p_{ab}$. Terms with $p_{ab}=0$ are defined by continuity.

In the device-independent setting, the first term must be minimized over all quantum realizations compatible with the observed correlation. We denote this set by
\begin{equation*}
\begin{aligned}
\mathcal{C}(P)=\bigl\{&
(\rho_{ABE},\{M_a^x\},\{N_b^y\}):\operatorname{Tr}\!\left[
\rho_{ABE}
(M_a^x\otimes N_b^y\otimes\mathbb{I}_E)
\right]\\
&\qquad=P(a,b\mid x,y)
\quad\forall\,a,b,x,y
\bigr\},
\end{aligned}
\end{equation*}
where the state and POVMs satisfy the usual normalization
and positivity conditions, and no dimension bound is imposed.
The relevant entropy is therefore
\begin{align*}
h^{x^\star}_A(P)&=\inf_{\mathcal{C}(P)}H(A\mid E)_{x^\star}\nonumber\\
&=\inf_{\mathcal{C}(P)}\left[-D\!\left(\rho_{AE}^{x^\star}
\,\middle\|\,\mathbb{I}_A\otimes\rho_E\right)\right],
\end{align*}
where $\rho_E=\operatorname{Tr}_{AB}\rho_{ABE}$ and
$D(\rho\|\sigma)=
\operatorname{Tr}[\rho(\log_2\rho-\log_2\sigma)]$. Similarly, for reconciliation from Bob to Alice,
\begin{equation*}
h_B^{y^\star}(P)
=
\inf_{\mathcal{C}(P)}
H(B\mid E)_{y^\star}.
\end{equation*}
Consequently, a device-independent lower bound on the
achievable asymptotic key rate for the input pair $(x^\star,y^\star)$ is given as
\begin{align*}
r_{A\to B}^{x^\star y^\star}(P)
&=
\bigl[
h_A^{x^\star}(P)-H(A|B)_{x^\star y^\star}
\bigr]_+,\\
r_{B\to A}^{x^\star y^\star}(P)
&=
\bigl[
h_B^{y^\star}(P)-H(B|A)_{x^\star y^\star}
\bigr]_+,
\end{align*}
where $[z]_+=\max\{0,z\}$. To obtain the largest certified key rate, we maximize over
the key-generation input pair and reconciliation direction:
\begin{equation*}
r_{\mathrm{DW}}(P)
=
\max_{x^\star,y^\star\in\{0,1\}}
\left\{
r_{A\to B}^{x^\star y^\star}(P),
r_{B\to A}^{x^\star y^\star}(P)
\right\}.
\end{equation*}Direct optimization of $h_A^x(P)$ and $h_B^y(P)$ is challenging because of the matrix logarithm and the optimization over quantum realizations of unrestricted dimension. The Brown--Fawzi--Fawzi (BFF) method~\cite{Brown2024}
provides computable lower bounds using rational
approximations to the logarithm obtained from
Gauss--Radau quadrature. We use the separate-node formulation, in which the optimization is performed independently for each quadrature node. For Alice-to-Bob reconciliation, the resulting bound is
\begin{equation*}
r_m(z)=\sum_{i=1}^{m}w_i\frac{z-1}{1+t_i(z-1)},
\end{equation*}
where $0<t_1<\cdots<t_{m-1}<t_m=1$, $w_i>0$, and $\sum_i w_i=1$.
These approximations satisfy $r_m(z)\leq\ln z$ for $z>0$ and converge pointwise
to $\ln z$ as $m\to\infty$.
The resulting variational bounds on relative entropy
yield lower bounds on the conditional von Neumann entropy.

For the separate-node formulation, considering Alice to Bob reconciliation, a lower bound is
\begin{equation*}
h_A^{x^\star}(P)\geq c_m+\sum_{i=1}^{m-1}\frac{w_i}{t_i\ln 2}\,v_{i,A}^{x^\star}(P),
\end{equation*}
where $c_m=\sum_{i=1}^{m-1}\frac{w_i}{t_i\ln 2},$ and for each $i$, $v_{i,A}^{x^\star}(P)$ is the infimum of
\begin{equation}
\begin{aligned}
&\sum_{a=0}^{1}\operatorname{Tr}\!\Bigl[
\rho\Bigl(M_a^{x^\star}\bigl(
Z_{a,i}+Z_{a,i}^{\dagger}\\[-0.3ex]
&\qquad\qquad+(1-t_i)Z_{a,i}^{\dagger}Z_{a,i}\bigr)
+t_iZ_{a,i}Z_{a,i}^{\dagger}\Bigr)\Bigr]
\end{aligned}
\end{equation}
subject to
\begin{equation}
\begin{aligned}
&\operatorname{Tr}[\rho M_a^xN_b^y]=P(a,b\mid x,y),\quad\forall\,a,b,x,y,
\\&\sum_a M_a^x=\mathbb{I},\quad\sum_b N_b^y=\mathbb{I},\quad\forall\,x,y,
\\&M_a^x\geq0,\quad N_b^y\geq0,\quad\forall\,a,b,x,y,
\\&[M_a^x,N_b^y]=0,\quad\forall\,a,b,x,y,
\\&[M_a^x,Z_{a',i}]=[N_b^y,Z_{a',i}]=0,
\\[-0.3ex]&\hspace{5em}\forall\,a,a',b,x,y,
\\&Z_{a,i}^{\dagger}Z_{a,i}
\leq\alpha_i^2\mathbb{I},\quad
Z_{a,i}Z_{a,i}^{\dagger}\leq\alpha_i^2\mathbb{I},\quad\forall\,a,\\&\rho\geq0,\qquad \operatorname{Tr}\rho=1,
\end{aligned}
\end{equation}
with $\alpha_i=\frac{3}{2}\max\!\left\{\frac{1}{t_i},\frac{1}{1-t_i}\right\}.$
Tensor-product identity operators have been suppressed in this expression. The auxiliary operators $Z_{a,i}$ are not assumed to be Hermitian. The endpoint contribution at $t_m=1$ is bounded analytically, giving the above constant $c_m$.

Each node optimization is a noncommutative polynomial
optimization problem, which we further relax to a
semidefinite program using the Navascu\'es--Pironio--Ac\'in (NPA) hierarchy.
The computation therefore involves two parameters: the number of quadrature nodes $m$ and the relaxation level $n$ of the NPA hierarchy. Writing the resulting entropy bound as $\underline{h}_{A,\mathrm{BFF}}^{x^\star;(m,n)}(P)$, we have
\begin{equation*}
 h_A^{x^\star}(P)\geq \underline{h}_{A,\mathrm{BFF}}^{x^\star;(m,n)}(P)
\end{equation*}
for every compatible quantum realization. The Bob-to-Alice bounds are obtained by interchanging
the roles of Alice and Bob.
For fixed $(m,n)$, define
\begin{equation*}
\begin{aligned}
r_{\mathrm{BFF},A\to B}^{xy}(P)
&=
\bigl[
\underline{h}_{A,\mathrm{BFF}}^{x;(m,n)}(P)
-H(A\mid B)_{xy}
\bigr]_+,\\
r_{\mathrm{BFF},B\to A}^{xy}(P)
&=
\bigl[
\underline{h}_{B,\mathrm{BFF}}^{y;(m,n)}(P)
-H(B\mid A)_{xy}
\bigr]_+.
\end{aligned}
\end{equation*}
The optimized BFF key-rate certificate is
\begin{equation*}
r_{\mathrm{BFF}}(P)
=
\max_{x,y\in\{0,1\}}
\left\{
r_{\mathrm{BFF},A\to B}^{xy}(P),
r_{\mathrm{BFF},B\to A}^{xy}(P)
\right\}.
\end{equation*}
In our calculations, we use NPA level $n=3$ and
$m=12$ Gauss--Radau quadrature nodes.
For brevity, these parameters are suppressed in
the entropy-bound notation in the main text. For fixed $m$, nested NPA relaxations provide nondecreasing lower bounds as $n$ increases. Increasing $m$ improves the underlying approximation to the logarithm, although strict improvement at each finite computational level is not guaranteed. Moreover, optimizing the quadrature terms separately can give a weaker bound than optimizing them jointly;
convergence of this separate-node formulation to $h_A^{x^\star}(P)$ is not guaranteed. We perform the numerical calculations using the DIQKA
implementation~\cite{Ulu2025PRL,ulu_DIQKAcode},
the \texttt{ncpol2sdpa}
package~\cite{Wittek2015,BrownNcpol2sdpa},
and the MOSEK solver~\cite{MOSEK}. We evaluate the BFF entropy bounds and the corresponding
information reconciliation costs for both the initial
and wired correlations. These quantities determine the
key-rate certificates used to identify activation
under the BFF criterion.

\section{Appendix~B: Tilted-CHSH Score Under One-Copy Local Wirings}
\label{app:losr}

We derive the maximum tilted-CHSH score $M_\beta(P)$ achievable from one copy of $P = qQ_\theta + hD_0 + \ell D_1$ via local operations and shared randomness (it is already mentioned that WCCPI and LOSR are equivalent in bipartite scenario when interconvertibility of correlations is considered), for $\beta \geq 0$.

\textit{Tilted-CHSH score of $P$}: In the original labeling, the single-party marginals of $P$ are $\langle A_0\rangle_P = qc + h - \ell$ and $\langle A_1\rangle_P = h - \ell$, where $c = \cos 2\theta$ and we have used $\langle A_0\rangle_{Q_\theta} = c$ and $\langle A_1\rangle_{Q_\theta} = 0$. The tilted-CHSH score $I_\beta(P) = S(P) + \beta\langle A_0\rangle_P$ evaluates to
\begin{equation}
I_\beta(P) = 2 + \delta q + \beta(qc + h - \ell),
\label{eq:tilted_score}
\end{equation}
where $\delta = S(Q_\theta) - 2$.

\textit{Maximization over one-copy local wirings.} Since $I_\beta$ is linear, the maximum over all one-copy local wirings — including shared randomness — is attained at a deterministic local wiring. Every deterministic local wiring falls into one of three cases:

(i) \textit{Input-Output discarding wirings:} where at least one party ignores an input or outputs a constant: the resulting box is local, so $I_\beta(\Lambda P) \leq 2 + \beta$.

(ii) \textit{Reversible relabelings that do not preserve $S$}: these map $S$ to another CHSH symmetry $S_k$, and since $S(Q_\theta) > 2$ implies $S_k(Q_\theta) \leq 2$ for all other symmetries, the transformed box satisfies $S'(P) \leq 2$, hence $I_\beta(\Lambda (P)) \leq 2 + \beta$.

(iii) \textit{CHSH-preserving relabelings}: consider the relabeling $A_0' = -A_1$, $A_1' = A_0$, $B_0' = B_1$, $B_1' = -B_0$. This preserves $S$ while transforming the tilted marginal to $\langle A_0'\rangle_P = -\langle A_1\rangle_P = \ell - h$, with the $Q_\theta$ marginal contribution vanishing since $\langle A_1\rangle_{Q_\theta} = 0$. Composing with the global output flip $(\pm A_x, \pm B_y)$ preserves $S$ while reversing the sign of $\langle A_0'\rangle_P$, so all four values $\pm\langle A_0\rangle_P$ and $\pm\langle A_1\rangle_P$ are attainable, as summarized in Table~\ref{tab:relabelings}.

\begin{table}[]
\centering
\renewcommand{\arraystretch}{1.3}
\begin{tabular}{lcc}
\hline\hline
Relabeling $(A_0', A_1'; B_0', B_1')$ & $\langle A_0'\rangle_P$ & Expanded value \\[2pt]
\hline
$(A_0, A_1; B_0, B_1)$ & $+\langle A_0\rangle_P$ & $qc + h - \ell$ \\[2pt]
$(-A_0, -A_1; -B_0, -B_1)$ & $-\langle A_0\rangle_P$ & $\ell - h - qc$ \\[2pt]
$(-A_1, A_0; B_1, -B_0)$ & $-\langle A_1\rangle_P$ & $\ell - h$ \\[2pt]
$(A_1, -A_0; -B_1, B_0)$ & $+\langle A_1\rangle_P$ & $h - \ell$ \\[2pt]
\hline\hline
\end{tabular}
\caption{CHSH-preserving relabelings and their induced tilted marginals.}
\label{tab:relabelings}
\end{table}

Combining all three cases, the exact formula for $M_\beta(P)$ over all one-copy local wirings is
\begin{multline}
M_\beta(P) = \max\big\{2 + \beta,\; \\
2 + \delta q + \beta \max(|qc + h - \ell|,\, |h - \ell|)\big\}, \quad \beta \geq 0.
\label{eq:Mbeta_general}
\end{multline}

\textit{Simplification regime.} The condition $|h - \ell| \leq |qc + h - \ell|$ holds if and only if
\begin{equation}
\ell - h \leq \frac{q\cos 2\theta}{2}.
\label{eq:simp_condition}
\end{equation}
For $\cos 2\theta \approx 0.841253$, $\ell - h$ is less than the right-hand side throughout the activation region (Eq.~\eqref{eq:activation_region}), and the general formula (Eq.~\eqref{eq:Mbeta_general}) simplifies to
\begin{equation}
M_\beta(P) = \max\left\{2 + \beta,\; 2 + \delta q + \beta(qc+\ell - h)\right\}.
\label{eq:Mbeta_simplified}
\end{equation}
This simplified form is used in the main text (Eq.~\eqref{eq:Mbeta}), and holds throughout the activation region considered in this work.
\end{document}